# On-chip anti-interference photonic convolution processor for microscopy images

KAIYUAN WANG[1], WEIJIE CHANG[2,*], AND YEWEN PU[1,*]

*[1]College of Computing and Data Science, Nanyang Technological University, Singapore 639798, Singapore*
*[2]School of Mechanical Engineering and Automation, Fuzhou University, Fuzhou 350108, Fujian, China*
*[*]changweijie@fzu.edu.cn and yewen.pu@ntu.edu.sg*

**Photonic computing offers high-speed, low power consumption convolution processing for microscopy images, addressing the computational demands of convolutional neural networks. However, in real-world scenarios, image quality degradation significantly affects the accuracy of feature extraction and object classification. In this work, an anti-interference photonic convolution processor using a learnable photonic interference compensator is proposed. The interference compensator reweights interference-affected input signals before photonic convolution to improve classification accuracy. The proposed photonic convolution processor is evaluated on the BloodMNIST microscopy-image dataset. With the learnable photonic interference compensator, classification accuracy improves from 69.75% to 91.26% under sCMOS gain nonuniformity and from 64.95% to 90.38% under uneven illumination.**

**Introduction.** Convolutional neural networks (CNNs) [1] have been widely applied to microscopy image processing, with the range of applications continuing to expand [2]. The resulting computational demands of microscopy image processing pose significant challenges to conventional electronic hardware [3]. As an alternative to electronic ANN implementations, photonic neural networks (PNNs) have emerged as a promising technology, providing advantages in broad bandwidth, low latency, and high energy efficiency [4,5].

Photonic convolution processors have been implemented using various integrated photonic devices, including Mach–Zehnder interferometers (MZIs), multimode interference (MMI) structures, and microring resonators (MRRs) [6,7]. For example, a reconfigurable silicon photonic mesh based on Mach-Zehnder interferometers (MZIs) has been proposed, which achieves 97.7% experimental classification accuracy on MNIST. This scheme shows an estimated reduction in total power consumption of up to 30% during training, compared with a single-layer digital CNN [8]. A microring resonator (MRR)-array-based photonic convolution architecture achieves a maximum computational throughput of 0.742 TOPS with a power consumption of 48.6 mW [9]. Recently, a photonic convolutional computing scheme based on cascaded MRRs has demonstrated cell image edge extraction and classification with accuracies above 95% [10]. However, current on-chip photonic convolution processors are primarily designed for clean input images, which differ substantially from the interference-affected images commonly encountered in practical microscopy. Interference in images can propagate through optical convolution layers and degrade inference accuracy.

Improving robustness against input distortions is therefore important for practical photonic convolution processing. One possible solution is to retrain and reconfigure the pretrained photonic convolution network to accommodate input distortions. However, this approach requires coordinated tuning of numerous optical weights, resulting in complex hardware control, challenging calibration, and increased tuning-related power consumption.

To address these challenges, we propose an anti-interference MRRs-based photonic convolution processor incorporating a learnable interference compensator (LIC). In the proposed processor, the LIC is placed before the photonic convolution layer. The LIC applies trainable transmission coefficients to reweight interference-affected input signals, while the pretrained convolution kernels and electronic classification network remain fixed. A two-stage training strategy first establishes the convolutional and classification weights using clean inputs and subsequently optimizes only the LIC coefficients under input distortions. Finally, we evaluate the anti-interference photonic convolution processor on the BloodMNIST microscopy-image dataset [11]. With the learnable photonic interference compensator, classification accuracy improves from 69.75% to 91.26% under sCMOS gain nonuniformity and from 64.95% to 90.38% under uneven illumination. The anti-interference photonic convolution processor holds great potential for robust microscopy image photonic convolution processing.

**Design principle.** Photonic convolution with multiple kernels can be implemented as matrix–vector multiplication (MVM) using microring resonator (MRR) arrays and wavelength-division multiplexing (WDM) [9,10]. For a flattened input patch $x_t$ presented in time slot t, the MVM can be expressed as

$$\mathbf{y}_t = \mathbf{W}\mathbf{x}_t. \tag{1}$$

The output of kernel $k$ for patch $\mathbf{x}_t$ is $y_{k,t} = {\mathbf{w}_k}^{\mathrm{T}}\mathbf{x}_t$. This Multiply-Accumulate (MAC) gives the output of kernel $k$ for patch $\mathbf{x}_t$, corresponding to one element of the MVM output vector. MRRs provide the optical weighting, while photodetection completes the summation. In each time slot, the elements of $\mathbf{x}_t$ are simultaneously encoded in the optical intensity of different wavelength channels. Successive patches are supplied in successive time slots, while the MRR-based kernels remain fixed. The outputs $y_{k,t}$ are assigned to their corresponding spatial positions to form the $k$-th output feature map. Thus, the MRRs and photodetector perform the MAC for each patch, and the temporal sequence of input patches implements the spatial sliding of the kernel. Multiple MRR arrays can process the same input patch with different kernels in parallel.

Fig. 1(a) shows conventional photonic convolution processing with an interference-affected input. The interference in the input propagates through the photonic convolution layer, degrading the extracted feature maps and potentially leading to misclassification. Fig. 1(b) shows the proposed anti-interference photonic convolution processing scheme, which introduces a learnable interference compensator before the fixed convolution layer. The LIC reweights the interference-affected input before convolution to reduce feature map degradation and improve classification accuracy, while the pretrained convolution kernels and classification network remain fixed.

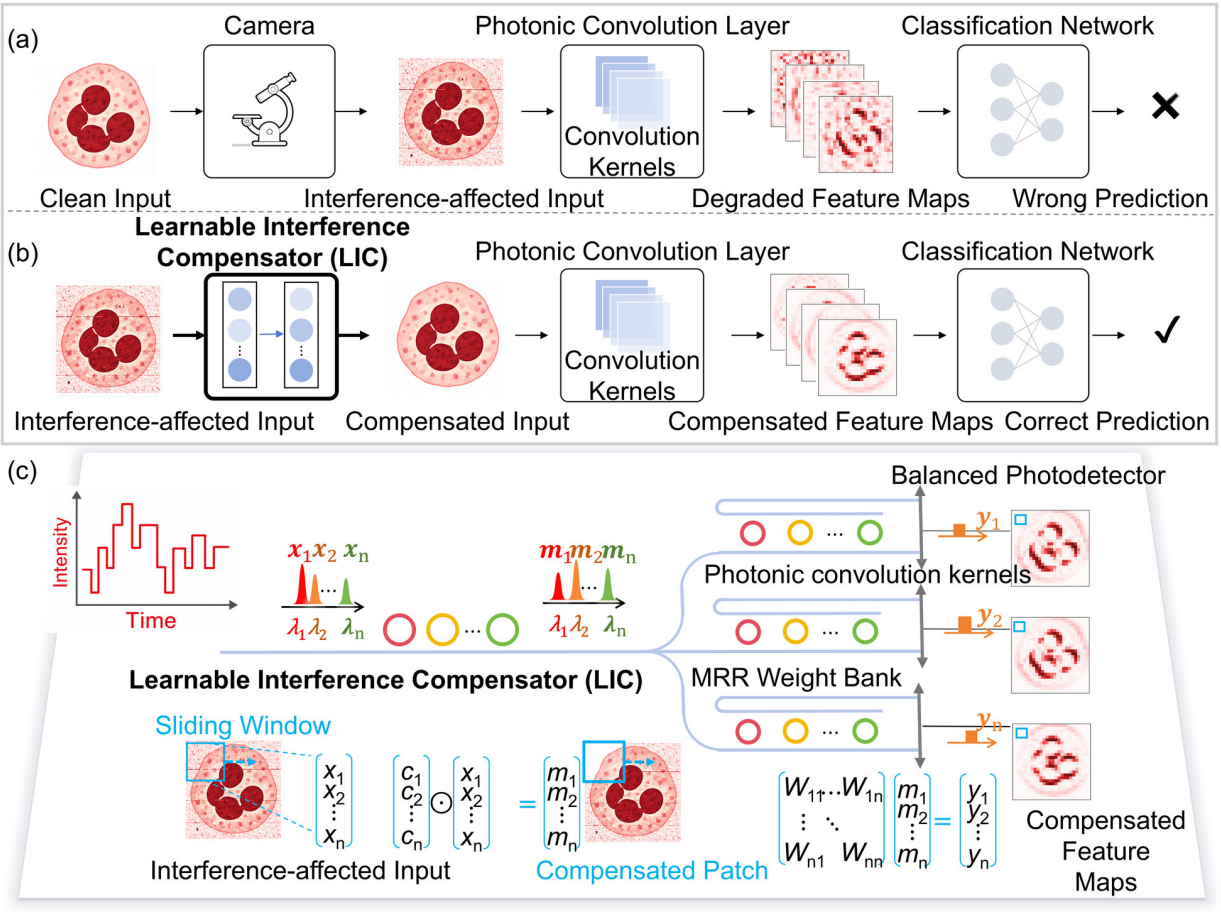

**Fig. 1.** Principle of the proposed anti-interference photonic convolution processor. (a) Conventional photonic convolution processing with an interference-affected input. (b) Anti-interference photonic convolution processing using a learnable interference compensator (LIC). (c) Implementation of the anti-interference photonic convolution processor.

Fig. 1(c) shows the principle of the proposed anti-interference photonic convolution processor. A sliding window extracts successive local patches from the interference-affected input image. Let $\mathbf{x}_t$ denote the interference-affected patch presented in time slot $t$. The LIC applies a learnable nonnegative coefficient to each patch element, producing the compensated patch

$$\mathbf{m}_t = \mathbf{c} \odot \mathbf{x}_t, \tag{2}$$

where $\odot$ denotes element-wise multiplication and $\mathbf{c}$ contains the coefficients in LIC. In the optical path, the patch elements are encoded in the optical intensities of separate wavelength channels. Each MRR in the LIC is tuned to encode the corresponding learned coefficient $c_i \in [0,1]$, reweighting the optical intensity of the *i*-th wavelength channel. Each coefficient corresponds to a relative position within the convolution window and is reused across successive patches.

The compensated patch is then distributed to the photonic convolution kernels based on MRR weight banks, and photodetectors sum the weighted elements to implement

$$\mathbf{y}_t = \mathbf{W}\mathbf{m}_t, \tag{3}$$

where each row of $\mathbf{W}$ represents a convolution kernel and $\mathbf{y}_t$ contains the convolution outputs for the compensated patch $\mathbf{m}_t$. Add-drop MRRs combined with balanced photodetectors (BPDs) enable signed kernel weights [12]. The output samples from successive patches are arranged according to their spatial positions to form the corresponding feature maps.

Fig. 2 illustrates the two-stage training procedure. As Fig. 2(a) shows, the LIC coefficients are set to unity in the first stage, leaving the input unchanged. The cross-entropy loss is used to train the photonic convolution kernels and electronic classification network. As Fig. 2(b) shows, the LIC is trained using interference-affected inputs in the second stage. Specifically, the pretrained convolution kernels and classification network parameters remain fixed. The cross-entropy loss is used to optimize only the LIC coefficients. When the input images are affected by a new interference, the processor is adapted by updating only the LIC coefficients through the second training stage. This avoids retraining the entire network and reduces the number of parameters to be optimized.

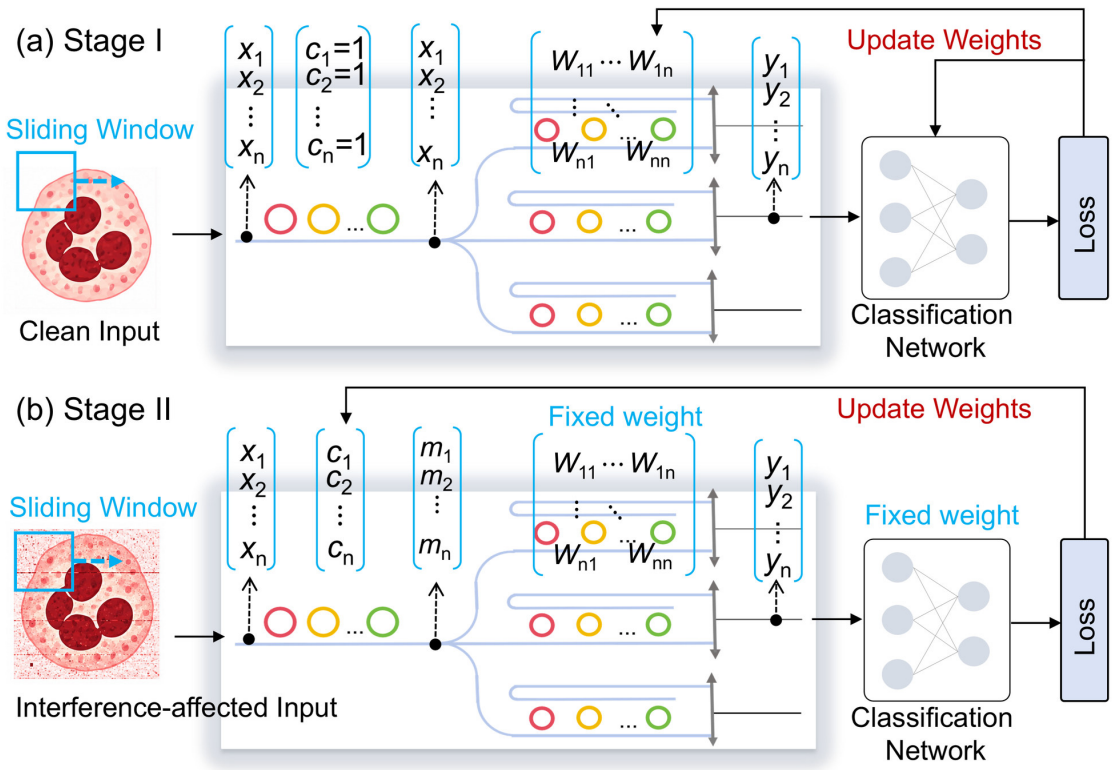

**Fig. 2.** Two-stage training procedure for the anti-interference photonic convolution processor. (a) Pretraining of the convolution kernels and classification network using clean inputs, with the LIC coefficients set to unity. (b) Training of the LIC using interference-affected inputs, with the pretrained convolution kernels and classification network fixed.

To illustrate the proposed scheme, the LIC is trained separately for two interference tasks, involving sCMOS gain nonuniformity [13] and uneven illumination [14]. sCMOS image acquisition is modeled as $Z_p = \gamma_p \mathrm{Pois}\{S_p(\tau)\} + N(0, \sigma_\mathrm{R}) + \beta_p$, where $\gamma_p$ is the pixel-dependent gain, $S_p(\tau)$ is the expected photon count, $N(0, \sigma_\mathrm{R})$ denotes Gaussian readout noise, and $\beta_p$ is the pixel-dependent offset. Task 1 retains only the multiplicative gain factor $\gamma_p$. Uneven illumination is modeled as $t(x, y) = t_0(x, y)M(x, y) + n(x, y)$, where $t_0(x, y)$ is the ideal image, $M(x, y)$ is a multiplicative illumination mask, and $n(x, y)$ is additive noise. Task 2 retains only the multiplicative illumination mask $M(x, y)$. For Task 1, the pixel-dependent gain factor $\gamma_p$ is sampled uniformly from [1, 1.3]. For Task 2, a $3 \times 3$ Gaussian profile is scaled to [1, 1.4], which serves as the illumination mask.

**Simulation results.** Figure 3 shows the optimization process of the proposed LIC for Task 1. Figure 3(a) shows the representative training dataset for Task 1, where the normalized clean Blood MNIST images are multiplied by the pixel-dependent gain factor $\gamma_p$. The dataset contains 11,959 training images for parameter optimization, 1,712 validation images for checkpoint selection, and 3,421 test images for performance evaluation. The photonic convolution layer contains four signed $3 \times 3$ kernels, pretrained together with the electronic classifier, which uses a residual network, for 30 epochs, followed by 30 epochs of LIC-only adaptation. Figure 3(b) shows the validation accuracy during the two-stage training process. After introducing gain nonuniformity in Stage II, the validation accuracy initially decreases and subsequently recovers through LIC optimization. Figure 3(c) shows the evolution of the nine LIC coefficients. The coefficients converge toward different transmission levels during the second training stage. Figure 3(d) presents the simulated through-port transmission spectra of the designed MRR before and after tuning to encode the learned sixth LIC coefficient. The resonance shift adjusts the through-port transmission at the operating wavelength to represent the learned coefficient. Moreover, all the coefficients are encoded as the through-port power transmissions of the nine LIC MRRs at their respective operating wavelengths. The design parameters and simulated transmission spectra of the nine MRRs are provided in supplemental document 1 (Sec. S1, Table S1, and Fig. S1).

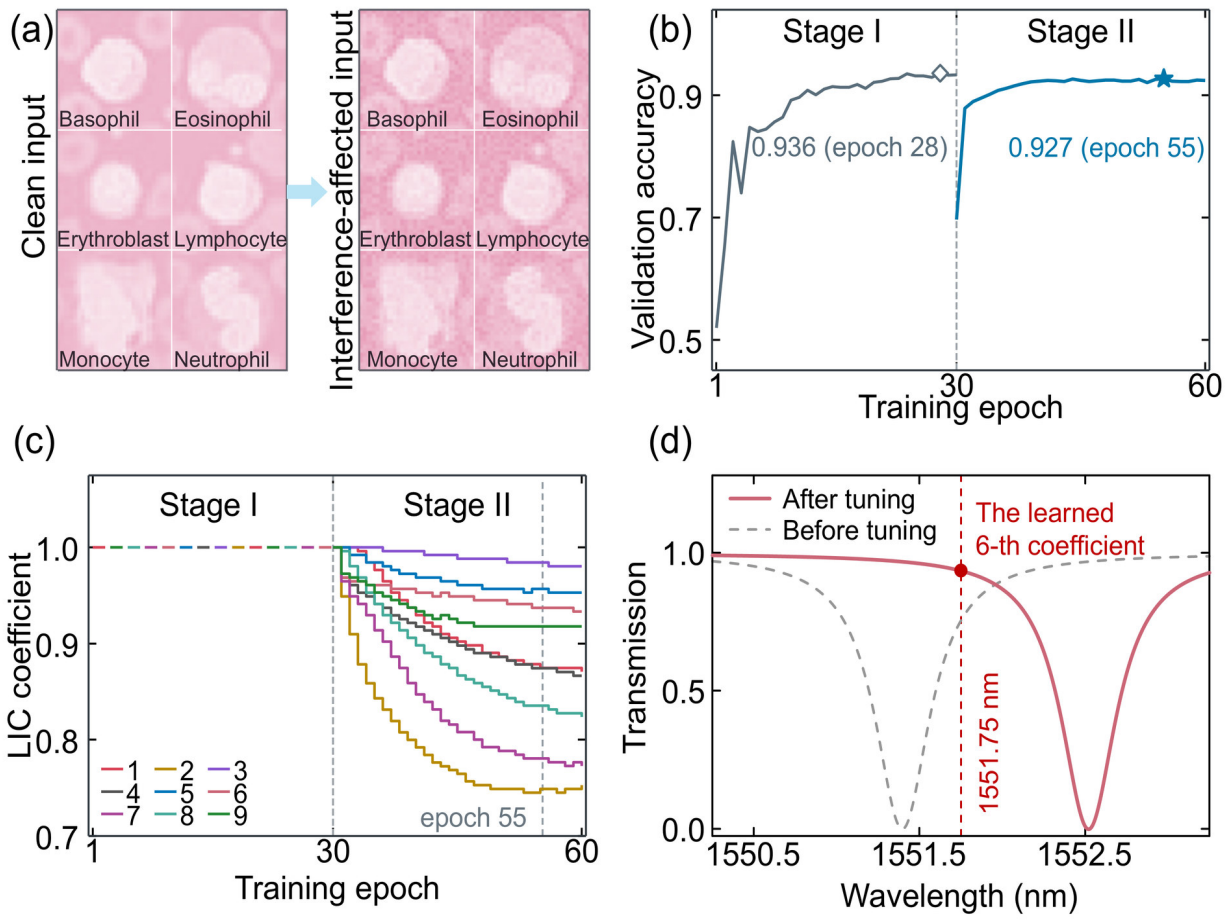

**Fig. 3.** Optimization process of the proposed LIC. (a) Representative dataset of task 1. (b) Validation accuracy during the two-stage training procedure. (c) Evolution of the nine LIC coefficients. (d) Illustrative MRR transmission tuning for encoding the learned sixth LIC coefficient.

Here, we also simulate the convolution process of the proposed processor, and the test system is shown in Fig. 4(a). Nine optical carriers at distinct wavelengths are generated by a laser array, intensity-modulated by MZI modulators driven by a waveform generator, and then multiplexed by an arrayed waveguide grating (AWG). The modulated optical powers in the nine wavelength channels encode the nine elements of the input vector $\mathbf{x}$ in each time slot. The input vector $\mathbf{x}$ is reweighted by nine LIC MRRs to produce the compensated vector $\mathbf{m}$. The MRRs in the LIC and the convolution weight banks share the same design parameters and through-port transmission characteristics, while the weight-bank MRRs include an additional drop port. The kernel weights are encoded by tuning the MRR transmission, with signed weights implemented using BPDs. The four convolution kernels transform the compensated vector $\mathbf{m}$ into the convolution output vector $\mathbf{y}$. Finally, the electrical output waveforms would be recorded by an oscilloscope (OSC).

The convolution process is first verified by extracting the feature maps of a neutrophil image from the BloodMNIST training set [11], with sCMOS gain nonuniformity applied. The LIC coefficients trained for Task 1 are loaded into the compensation MRRs by tuning their through-port power transmissions. The interference-affected image is divided into 784 overlapping 3×3 patches using a stride of 1 and one-pixel zero padding. Each patch is flattened into a nine-element vector and encoded in parallel across nine wavelength channels. Successive patches form the temporal sequences. At an assumed symbol rate of 1 Gbaud per channel, each patch occupies 1 ns, giving a total input duration of 784 ns per image. Fig. 4(b) shows the nine-channel input sequences, and Fig. 4(c) shows the compensated sequences obtained by applying the learned LIC coefficients. Fig. 4(d) presents the corresponding outputs of the four signed convolution kernels. Figs. 4(e)–4(g) show magnified views of the selected time interval in Figs. 4(b)–4(d), respectively. The four feature maps in the inset of Fig. 4(g) are recovered by arranging the output samples according to their patch positions. The compensated-image inset in Fig. 4(f) is obtained by averaging overlapping compensated patches. These simulation results demonstrate the convolution functionality of the proposed photonic convolution processor.

Following the convolution process described above, we feed the resulting feature maps into the electronic classification network to evaluate classification accuracy and the effectiveness of the LIC. For Task 1, sCMOS gain nonuniformity is simulated using a random spatial gain, and we compare the classification performance of the proposed processor with and without the LIC.

Figures 5(a) and 5(b) show the normalized confusion matrices without and with compensation, respectively. The processor with the LIC achieves a classification accuracy of 91.26%, which is 21.51 percentage points higher than that without compensation. In particular, the recall of platelets and monocytes increases from 12% to 100% and from 52% to 83%, respectively, after LIC compensation. Figure 5(c) shows four representative convolution feature maps without the LIC, with the LIC, and under clean input conditions. The clean reference feature maps are obtained by applying the same fixed convolution kernels to the clean input. The mean squared error (MSE) relative to the clean reference feature maps, averaged over the four displayed feature maps, decreases from $9.35 \times 10^{-3}$ to $2.06 \times 10^{-3}$ after compensation. This corresponds to an approximately 78.0% reduction in the average MSE of the four displayed feature maps. Figure 5(d) reports feature-map MSE for the eight cell classes. The feature-map MSE decreases across all eight cell classes following LIC compensation.

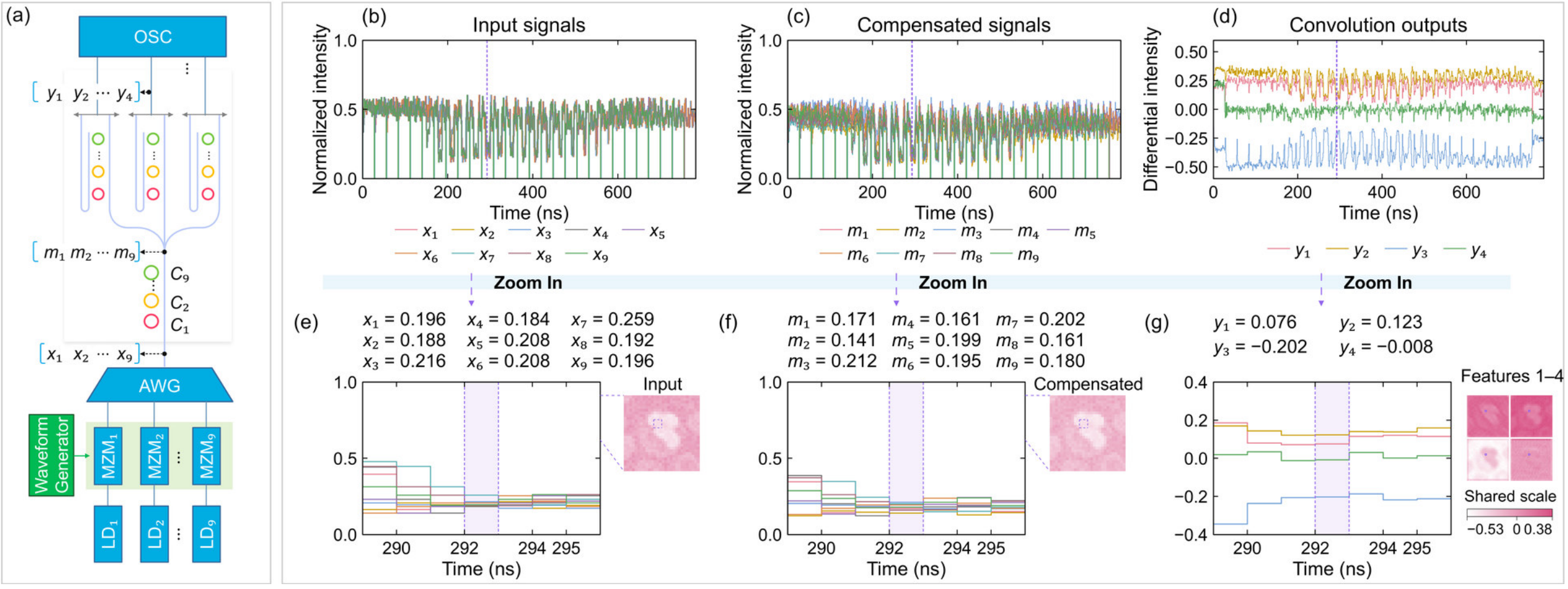

**Fig. 4.** Convolution process of the proposed anti-interference photonic processor. (a) Test system with laser diodes (LDs), Mach–Zehnder modulators (MZMs), a waveform generator, an arrayed waveguide grating (AWG), the processor, and an oscilloscope (OSC). (b)–(d) Input, compensated, and convolution-output signals. (e)–(g) Corresponding magnified intervals; insets show the input image, compensated image, and four feature maps.

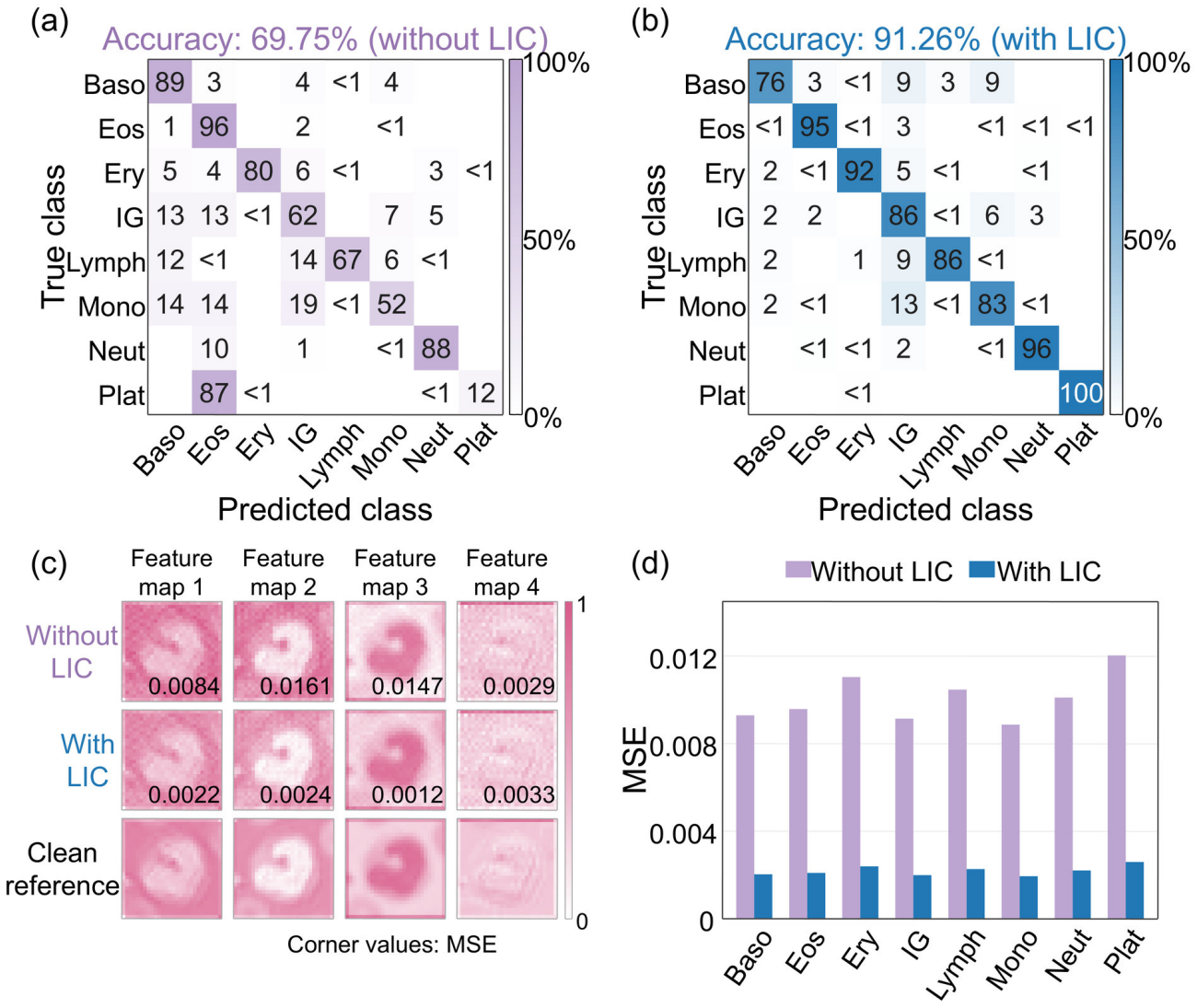

**Fig. 5.** Performance evaluation of Task 1. (a), (b) Confusion matrices without and with LIC. (c) Four feature maps and clean references. (d) Feature-map MSE relative to the clean reference for the eight cell classes, without and with the LIC.

For Task 2, we also compare the performance. Figures 6(a) and 6(b) show confusion matrices without and with the LIC, respectively. The processor with the LIC achieves a classification accuracy of 90.38%, compared with 64.95% without compensation, corresponding to an improvement of 25.43 percentage points. Figure 6(c) shows the corresponding feature maps. Three of the four normalized maps show reduced MSE, with their average decreasing from $7.46×10^{-3}$ to $3.63×10^{-3}$. Across all 3421 test images, raw feature MSE decreases from $4.53×10^{-3}$ to $2.19×10^{-3}$; Fig. 6(d) reports class-wise values.

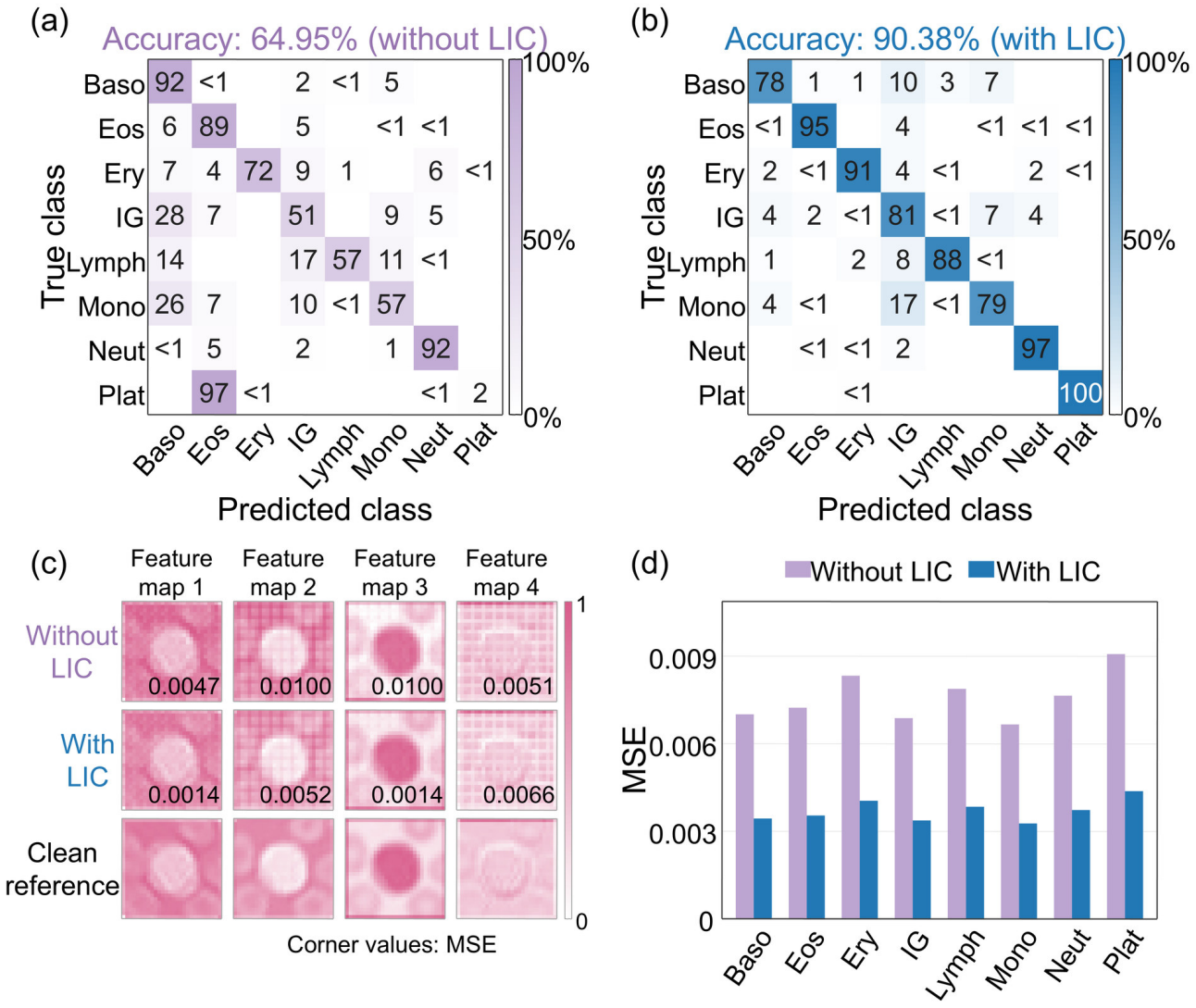

**Fig. 6.** Performance evaluation of Task 2. (a), (b) Confusion matrices without and with LIC. (c) Four normalized feature maps and clean references. (d) Raw feature-map MSE relative to the clean reference for the eight cell classes, without and with the LIC.

**Discussion.** Retraining the photonic convolution layer also restores classification accuracy under input interference. To compare this approach with LIC adaptation, we randomly reinitialize and retrain the 36 convolution weights for 30 epochs while freezing the pretrained electronic classifier. The test accuracy curves for LIC-only adaptation and convolution-layer retraining, recorded during training for both tasks, are shown in Fig. S2 of Supplement 1. Convolution-layer retraining reaches 91.11% test accuracy under Task 1, compared with 91.26% for LIC adaptation. For Task 2, convolution-layer retraining and LIC adaptation achieve 89.94% and 90.38%, respectively. Both methods are evaluated on the same 3,421 test images. These results show similar classification accuracy, while convolution-layer retraining optimizes 36 weights and LIC adaptation optimizes only nine compensation coefficients without modifying the pretrained convolution kernels. More generally, for an $N×N$ MRR weight bank, the anti-interference photonic convolution processor requires tuning only N MRRs under input interference, compared with $N^2$ MRRs in conventional convolution-layer retraining.

**Conclusion.** In conclusion, an anti-interference photonic convolution processor based on MRRs is proposed. Specifically, a learnable photonic interference compensator (LIC) is placed before the photonic convolution layer. The LIC applies trainable transmission coefficients to reweight interference-affected input signals, while the pretrained convolution kernels and electronic classification network remain fixed. A two-stage training strategy first establishes the convolutional and classification weights using clean inputs and subsequently optimizes only the LIC coefficients under input distortions. On BloodMNIST, classification accuracy improves from 69.75% to 91.26% under sCMOS gain nonuniformity and from 64.95% to 90.38% under uneven illumination. The proposed scheme holds great potential for robust microscopy image processing.

**Funding.** National Natural Science Foundation of China (62205064).

**Disclosures.** The authors declare no conflicts of interest.

**Data availability.** Data and code are available from the corresponding authors upon reasonable request.

**Supplemental document.** See Supplement 1 for supporting content.

# FULL REFERENCES

# ON-CHIP ANTI-INTERFERENCE PHOTONIC CONVOLUTION PROCESSOR FOR MICROSCOPY IMAGES: SUPPLEMENTAL DOCUMENT

## S1. Design parameters and transmission spectra of the nine microring resonators in the learnable interference compensator

Table S1 summarizes the design parameters of the nine silicon rib microring resonators (MRRs) that collectively constitute the learnable interference compensator (LIC), arranged in ascending order of ring radius. The waveguide cross section, coupling gap, and four ring radii are adopted from Ref. [1], while five additional smaller ring radii are selected for the proposed nine-channel LIC.

**Table S1. Geometrical and spectral parameters of the nine LIC microring resonators.**

| Ring | R (μm) | W (nm) | H (nm) | Slab (nm) | Gap (nm) | Q factor | FSR (nm) | FWHM (nm) |
| --- | --- | --- | --- | --- | --- | --- | --- | --- |
| 1 | 8.756 | 450 | 220 | 90 | 240 | 3843 | 11.628 | 0.4024 |
| 2 | 8.763 | 450 | 220 | 90 | 240 | 3844 | 11.631 | 0.4025 |
| 3 | 8.769 | 450 | 220 | 90 | 240 | 3844 | 11.633 | 0.4026 |
| 4 | 8.776 | 450 | 220 | 90 | 240 | 3845 | 11.637 | 0.4027 |
| 5 | 8.789 | 450 | 220 | 90 | 240 | 3847 | 11.642 | 0.4029 |
| 6 | 8.800 | 450 | 220 | 90 | 240 | 3849 | 11.647 | 0.4031 |
| 7 | 8.813 | 450 | 220 | 90 | 240 | 3851 | 11.653 | 0.4033 |
| 8 | 8.826 | 450 | 220 | 90 | 240 | 3853 | 11.659 | 0.4035 |
| 9 | 8.839 | 450 | 220 | 90 | 240 | 3855 | 11.665 | 0.4037 |

Here, W, H, and slab denote the rib width, silicon thickness, and residual slab thickness, respectively, corresponding to an etch depth of 130 nm. The ring 6-9 with radii of 8.800, 8.813, 8.826, and 8.839 μm are adopted from Ref. [1].

The through-port power transmission spectra of the nine MRRs before tuning, shown in Fig. S1, are calculated using the transfer-matrix method (TMM). The resonance wavelengths are tuned by varying the effective refractive indices, which can be achieved through thermo-optic tuning using integrated heaters.

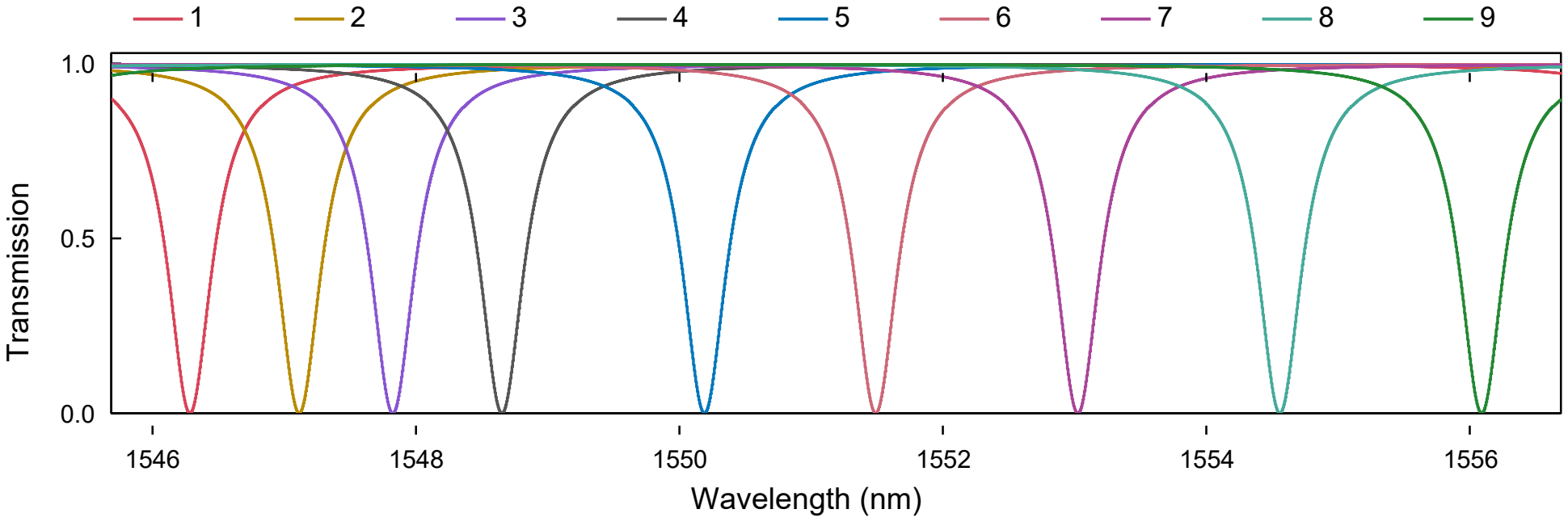

Fig. S1. Calculated through-port power transmission spectra of the nine individual MRRs before tuning. The ring numbers correspond to those listed in Table S1.

The loaded quality factor (Q) is defined as the ratio of the resonance wavelength to the resonance linewidth, expressed as the full width at half maximum (FWHM). The free spectral range (FSR) is defined as the wavelength spacing between adjacent resonances of the same MRR. All spectral parameters are calculated from the idealized MRR model before tuning.

Following Ref. [2], the nominal number of wavelength-division multiplexing (WDM) channels is estimated as $N = FSR/(2 \times FWHM)$. Using the minimum FSR and maximum FWHM in Table S1 yields $N \approx 11.628/(2 \times 0.4037) \approx 14.4$, exceeding the nine WDM channels employed in the proposed LIC.

## S2. Comparison with convolution-layer retraining

To compare LIC adaptation with convolution-layer retraining, the 36 weights of the four $3 \times 3$ convolution kernels are randomly reinitialized and retrained for 30 epochs, while the pretrained electronic classifier remains fixed. In contrast, LIC adaptation preserves both the pretrained convolution kernels and the electronic classifier, while optimizing only the nine LIC coefficients. Both methods are evaluated on the same 3,421-image BloodMNIST test set.

Figure S2 compares the evolution of test accuracy during the 30-epoch training process for both interference tasks. For Task 1 (sCMOS gain nonuniformity), convolution-layer retraining and LIC adaptation achieve test accuracies of 91.11% and 91.26%, respectively. For Task 2 (uneven illumination), the corresponding test accuracies are 89.94% and 90.38%, respectively. These results demonstrate that LIC adaptation achieves comparable classification accuracy while optimizing only nine compensation coefficients, compared with 36 convolution weights in convolution-layer retraining.

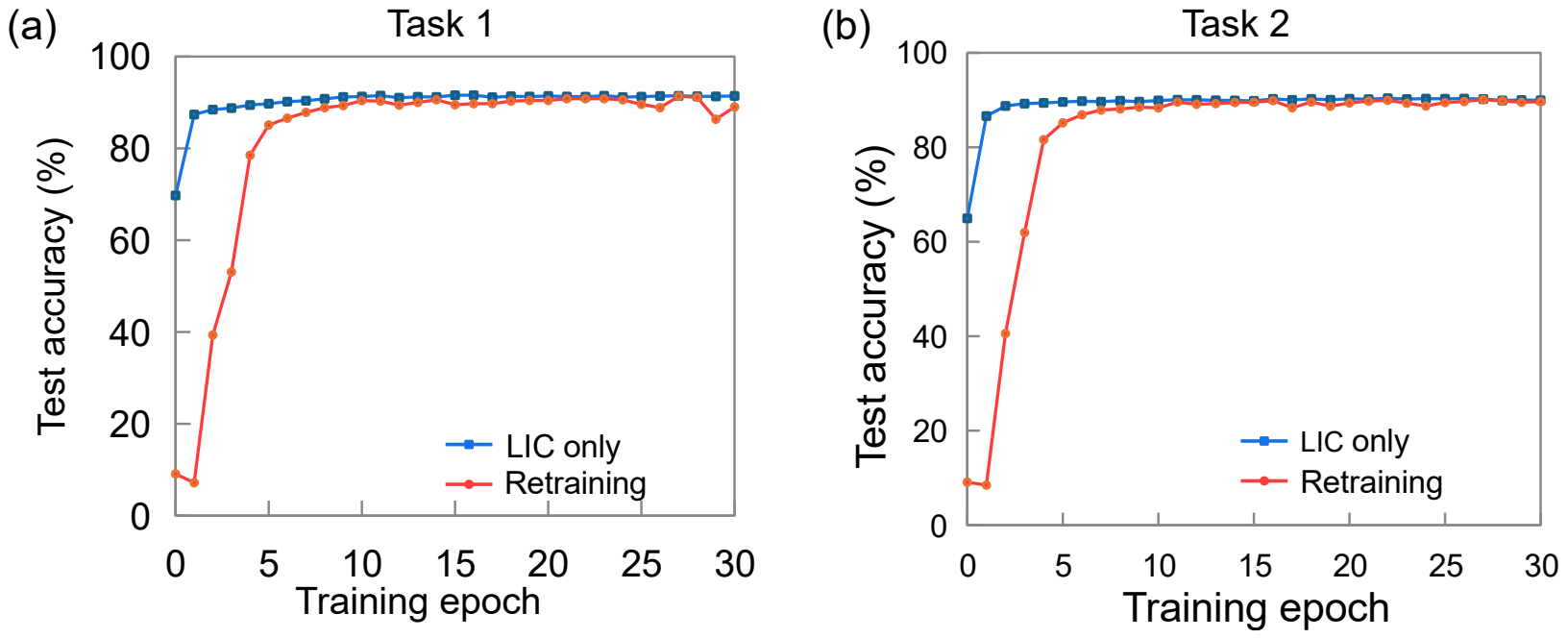

Fig. S2. Test accuracy during LIC adaptation and convolution-layer retraining for (a) Task 1 and (b) Task 2. The pretrained electronic classifier remains fixed in both methods, while the convolution kernels are fixed only during LIC adaptation.